\documentclass[twocolumn,aps,prb,10pt,superscriptaddress]{revtex4-2}

\usepackage{graphicx}
\usepackage{xcolor}
\usepackage{physics}
\definecolor{linkpurple}{HTML}{634487}
\usepackage[colorlinks=true,linkcolor=linkpurple,citecolor=linkpurple,urlcolor=linkpurple]{hyperref}
\usepackage{stix}
\usepackage{amsmath}
\usepackage{amsthm}
\usepackage{braket}

\newtheorem{Theorem}{Theorem}[section]

\newcommand{\supplement}[1]{%
  \onecolumngrid%
  \clearpage%
  \title{#1}%
  \maketitle%
  \setcounter{equation}{0}%
  \setcounter{figure}{0}%
  \setcounter{table}{0}%
  \setcounter{page}{1}%
  \renewcommand{\thesection}{S\arabic{section}}%
  \renewcommand{\thesubsection}{\Alph{subsection}}%
  \renewcommand{\theequation}{S\arabic{equation}}%
  \renewcommand{\thefigure}{S\arabic{figure}}%
  \renewcommand{\thetable}{S\Roman{table}}%
  \renewcommand{\thepage}{S\arabic{page}}%
  \numberwithin{figure}{section}%
  \numberwithin{table}{section}%
  \numberwithin{equation}{section}%
  \onecolumngrid%
}

\makeatletter
\def\maketitle{
\@author@finish
\title@column\titleblock@produce
\suppressfloats[t]}
\makeatother

\newcommand{\bv}[1]{\boldsymbol{#1}}
\renewcommand{\Re}{\mathrm{Re}}
\renewcommand{\Im}{\mathrm{Im}}
\renewcommand{\paragraph}[1]{\par\textit{#1}~--~\ignorespaces}
\newcommand{\emsection}[1]{\par\addvspace{9pt}{\centering\textbf{#1}\par}\nobreak\vspace{5pt}}
\newcommand{\emrun}[1]{\textit{#1--}~\ignorespaces}

\def\paperAuthors{%
    \author{Jun Wei Tan}
    \thanks{These authors contributed equally}
    \affiliation{Department of Physics, National University of Singapore, Singapore 117551, Republic of Singapore}
    \affiliation{Institut für Theoretische Physik und Astrophysik and Würzburg-Dresden Cluster of Excellence ctd.qmat, Universität Würzburg, 97074 Würzburg, Germany}
    \author{Russell Yang}
    \thanks{These authors contributed equally}
    \affiliation{Department of Physics, National University of Singapore, Singapore 117551, Republic of Singapore}
    \author{Han-Ze Li}
    \email[Corresponding author: ]{hanzeli@u.nus.edu}
    \affiliation{Department of Physics, National University of Singapore, Singapore 117551, Republic of Singapore}
    \author{Ching Hua Lee}
    \email{phylch@nus.edu.sg}
    \affiliation{Department of Physics, National University of Singapore, Singapore 117551, Republic of Singapore}
    }
\def\paperTitle{%
  Non-Hermitian splash states: harnessing degenerate states as a global ultra-strong amplifier
}

\begin{document}

\title{\paperTitle}
\paperAuthors

\date{\today}

\begin{abstract}
    In non-Hermitian lattices, it is generally taken for granted that a stronger response requires stronger or more extensive non-Hermiticity. Intuitively, this is because exceptional points, the non-Hermitian skin effect (NHSE) and impurity-induced localization all rely on finite non-Hermiticity. In this work, we demonstrate how this conventional scenario can be dramatically violated: In a phenomenon which we term the non-Hermitian \textit{splash state}, reversing a single, arbitrarily weakly non-reciprocal bond drives every initial state onto a line spanning the entire lattice; even more dramatically than the bounded dynamics of globally aligned non-Hermiticity. This unexpected behavior arises from a level whose degeneracy grows with the system size $L$, which enhances the growth rate induced by the bond to $\propto1/L$, against $1/L^2$ for all others. Splash states are fundamentally distinct from the NHSE, possessing neither a threshold nor a localization length, and constitute the non-Hermitian counterpart of a nesting instability. Requiring only a straight line of degenerate momenta, as in the square and honeycomb lattices, they are platform-agnostic, and can be identified through a line-shaped steady state in generic non-Hermitian metamaterials and quantum simulators.
\end{abstract}

\maketitle

How a system responds to a weak, local perturbation underlies sensing and control across physics. Non-Hermitian systems are sought-after for their extreme sensitivity to perturbations~\cite{bergholtz2021exceptional,ashida2020nonhermitian,okuma2023nonhermitian,ding2022nonhermitian,sone2026hermitian}, as exhibited in photonic~\cite{elganainy2018non,feng2017non,ozdemir2019parity,weidemann2020topological,xiao2020nonhermitian,liu2024localization,sun2024photonic}, electrical~\cite{lee2018topolectrical,helbig2020generalized,hofmann2020reciprocal,zou2021observation,zhang2024observation,zou2024experimental,guo2024scale,chen2026implementing,tang2026nonabelian,jiang2026engineering,sahin2025topolectrical}, acoustic and mechanical~\cite{ghatak2020observation,zhou2023observation,wang2025flatband,yuan2026experimental,zhang2026harmonic} metamaterials, synthetic quantum platforms~\cite{liang2022dynamic,zhao2025two,shen2025observation} as well as bulk materials and devices~\cite{li2026discovery,ochkan2024non}. This sensitivity has always been associated with exceptional points (EPs), which respond to perturbations as non-analytic power-law singularities~\cite{wiersig2014enhancing,hodaei2017enhanced,chen2017exceptional,wiersig2020review}, as well as the non-Hermitian skin effect (NHSE), which non-reciprocally pumps all states towards a boundary~\cite{hatano1996localization,yao2018edge,lee2019anatomy,kunst2018biorthogonal,okuma2020topological,zhang2020correspondence,yokomizo2019nonbloch,lin2023topological,zhang2025algebraic,wu2025hybrid,kawabata2025hopf,wang2026gap}.

While NHSE accumulation may appear relentless~\cite{guo2021exact,edvardsson2022sensitivity,li2020critical,qin2023universal,budich2020nonhermitian,mcdonald2020exponentially,parto2023enhanced,konye2024ohmmeter}, it requires hopping asymmetry across an \emph{extensive} number of couplings~\footnote{Even in unbounded periodic systems with impurities, the NHSE still results in scale-free or modified asymptotic state profiles~\cite{li2021impurity,molignini2023anomalous,yilmaz2024scalefree,li2024universal,wang2025observation,li2023scalefree,kokkinakis2025impurity,liu2026impurity}}\nocite{li2021impurity,molignini2023anomalous,yilmaz2024scalefree,li2024universal,wang2025observation,li2023scalefree,kokkinakis2025impurity,liu2026impurity}. 
EP sensitivity, on the other hand, requires fine tuning unless symmetry-protected~\cite{wiersig2020review,loughlin2024exceptional,wang2026exceptional}.  
As such, we intuitively expect a stronger response to require more non-reciprocal bonds, and a weak, local perturbation to elicit but a weak, local response. 

Nowhere does this intuition seem safer than for a single modified bond, which is, after all, but an impurity. In Hermitian lattices, an isolated impurity at most affects the local neighbourhood. Additionally, it has an effect which decay away from it~\cite{koster1954wave}; and it also takes an extensive number of them (i.e. disorder) to Anderson-localize the eigenstates~\cite{anderson1958absence,abrahams1979scaling}. A lone impurity bond in a lattice with neither NHSE nor EPs would thus seem the last place to look for a dramatic response. In this work, we discover that it is precisely there that a profoundly new type of non-Hermitian sensitivity resides. This sensitivity is rooted in neither NHSE nor EP physics, but in macroscopic degeneracy, i.e., an energy level whose degeneracy grows with the system size, which the flip of a single impurity bond suffices to unlock. This is fundamentally distinct from the edge burst~\cite{xue2022edgeburst,hu2023steadystate,yang2025realtime,xue2025nonbloch}, edge accretion~\cite{li2026edge} and impurity-induced loss bursts~\cite{liu2026impurity}, where a boundary or impurity terminates an already non-reciprocal bulk; with the response stays remaining local its in vicinity. Here, by contrast, the lattice harbors no NHSE for an effective boundary to act on, and one arbitrarily weak bond suffices for a growing state which spans the entire system rather than its vicinity. This is because the former effects are all inherited from the NHSE. Meanwhile, macroscopic degeneracy is commonly  epitomized by flat bands~\cite{leykam2018artificial,bergman2008band,rhim2019classification}, which have recently been explored in conjunction with the NHSE~\cite{banerjee2024flatbands,wang2025flatband,wang2026gap}. Yet a flat band, as we shall see, is only weakly required in this new state. This is because conventional flat bands merely give rise to compact localized states, which keep the response bound to the impurity. This condition is highly relaxed into a regime where only some macroscopic degeneracy is needed for the response to be amplified, but not so much that all the states become compactly localized. This far more modest type of flatness, far from being exotic, already commonly occurs in the square and honeycomb lattices~\cite{hirsch1985two,nandkishore2012chiral}.

\begin{figure*}
    \centering
    \includegraphics[width=\linewidth]{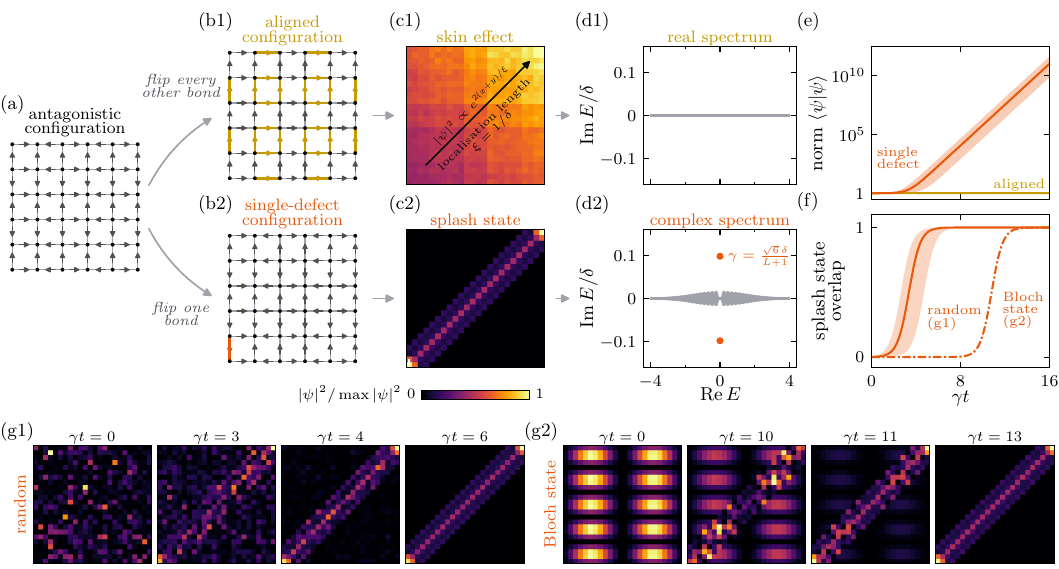}
    \caption{\textbf{Creation of a \emph{splash state}}, whereas globally aligned bonds yield only the non-Hermitian skin effect (NHSE). Bonds of an $L\times L$ square lattice under open boundary conditions carry hoppings $e^{\pm\delta}$ along and against their arrows [Eq.~\eqref{eq:H}]. (a) Antagonistic configuration, whose alternating arrows give no NHSE. From it, (b1) reversing every other bond (yellow) yields the aligned configuration, whereas (b2) reverses a single bond (orange). (c) Resulting state $\abs{\psi}/\max\abs{\psi}$ at $\gamma t=10$, averaged over initial states: (c1) The aligned configuration merely imposes the skin envelope $e^{\delta(x+y)}$ (arrow), whereas (c2) the single reversed bond yields the splash state along a diagonal. (d) Spectrum, which is exactly real in (d1), whereas (d2) exhibits one pair $\pm i\gamma$ (orange dots) given by End Matter Eq.~\eqref{eq:gammasq}, a factor of $6.8$ above all other $\abs{\Im E}$. (e) Norm of random initial states, growing as $e^{2\gamma t}$ for the single reversed bond (orange) but remaining bounded for the aligned configuration (yellow). The median is drawn in the solid line with the shaded region representing the 5-95th percentile. (f) Overlap $F=\abs{\langle\psi_+|\psi(t)\rangle}^2/\langle\psi(t)|\psi(t)\rangle$ with the splash state $\psi_+$ [Eq.~\eqref{eq:state}] for random initial states, with the median and the 5-95th percentile marked (solid line), and a Bloch state with nonzero total momentum along the diagonal, revealing convergence within a few $\gamma^{-1}$ for all instances. The time evolution of the densities is shown in (g1) and (g2). Parameters used are $L=24$ and $\delta=10^{-2}$.}
    \label{fig_1}
\end{figure*}

We term the resulting states non-Hermitian \emph{splash states}, in allusion to long range propagation in fluid dynamics created by a single local disturbance. In the same spirit, the flip of a single bond does not merely disturb its vicinity, as an ordinary impurity would, but ``splashes'' across the entire lattice (Fig.~\ref{fig_1}). It does so, moreover, in a manner completely divorced from the strength of the flip. A splash state thus entails a response which is global and dynamically dominant even though its cause is local and arbitrarily weak. Therein lies the paradox which this work resolves, namely how the weakest and most local of perturbations can outweigh an extensive number of them. To this end, we first pit a single flipped bond against the conventional NHSE, and then trace its unexpected dominance, in closed form, to a completely new mechanism.

\paragraph{Physical setup for splash states}
Far from requiring an elaborate design, splash states can easily occur in the simplest of lattices, with weakly
asymmetric nearest-neighbor hoppings as their only ingredient. As an archetypal example, consider an $L\times L$ square lattice of sites $\bv r=(x,y)$ under open boundary conditions (OBCs), in which every bond carries a hopping $e^{\delta}$ along its arrow and $e^{-\delta}$ against it [Fig.~\ref{fig_1}(a)],
\begin{equation}
    H=\sum_{\langle ij\rangle}\qty(e^{\delta}\lvert i \rangle\!\langle j\rvert+e^{-\delta}\lvert j \rangle\!\langle i\rvert).
    \label{eq:H}
\end{equation}
We consider
the antagonistic configuration of alternating arrows, in which the non-reciprocity of consecutive bonds cancels, such that its spectrum is real and its eigenstates are extended, i.e., there is no NHSE.

\begin{figure*}
    \centering
    \includegraphics[width=\linewidth]{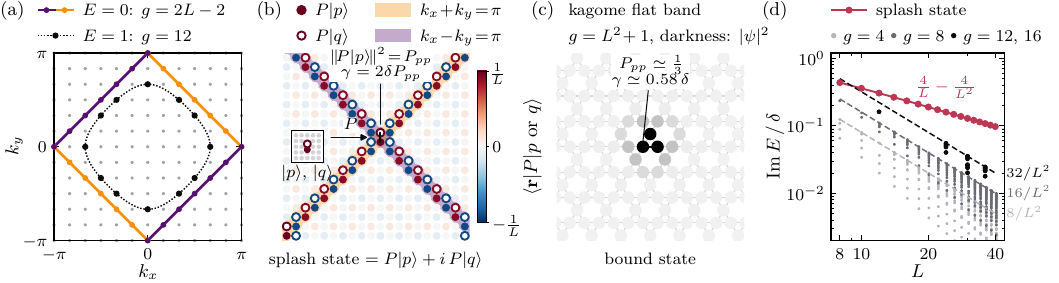}
    \caption{\textbf{Splash state as a distinct form of disorder.} (a) Allowed momenta under periodic boundary conditions (grey), indicating that the level $E=0$ comprises $g=2L-2$ momenta on nested lines (orange, purple), with the next highest degeneracy being a $g=12$ level at $E=1$. (b) Projection $\mel{\bv r}{P}{p}$ of a site $p$ (circled) onto this level [End Matter Eq.~\eqref{eq:Pperiodic}], revealing one non-decaying diagonal per pair of nested lines (shaded). (c) In contrast, the flat band projector is trivial, projecting states on the bond back onto themselves. (d) $\Im E/\delta$ versus $L$, with the splash state (red) scaling with $1/L$ as in Eq.~\eqref{eq:gL} (solid). The hierarchy of all other states follows their degeneracy, scaling with $1/L^2$ with a $g$-dependent prefactor. Parameters used are $L=12$ and $\delta=10^{-2}$.}
    \label{fig_2}
\end{figure*}

\paragraph{Splash state vs.\ NHSE}
To showcase the far stronger response of our splash state mechanism, we consider perturbing the antagonistic configuration in two ways, at the same non-reciprocity strength $\delta$. First, to effect the NHSE, we reverse every other bond, thus aligning entire rows and columns, each aligned column rescaling every eigenstate by $e^{2\delta}$ across it.
This aligns all hopping asymmetries~[Fig.~\ref{fig_1}(b1)], reducing to none other than the conventional NHSE: Each row and column is a Hatano--Nelson chain~\cite{hatano1996localization}, such that every eigenstate acquires the same skin envelope $e^{\delta(x+y)}$~\cite{lee2019anatomy,okuma2020topological,li2020critical}. Despite being the collective consequence of $L(L-2)$ reversed bonds, this NHSE merely results in a state envelope profile with decay length $1/\delta$, which can appear smooth for $1/\delta>L$ i.e. the density varies by a factor of about $2.5$ for $L=24$ and $\delta=10^{-2}$ [Fig.~\ref{fig_1}(c1)]. Crucially, the envelope is all that changes, as the spectrum remains exactly real [Fig.~\ref{fig_1}(d1)], such that the evolution $e^{-iHt}$ stays asymptotically bounded [Fig.~\ref{fig_1}(e)] and amplifies no specific state.

Next suppose that, instead of flipping whole columns to effect the NHSE, we instead  reverse just a single bond, chosen at the corner for simplicity [Fig.~\ref{fig_1}(b2)]. While one bond flip should intuitively matter far less, remarkably, the opposite (our \emph{splash state} mechanism) occurs: No smooth envelope develops, but a pair of eigenvalues $E=\pm i\gamma$ leaves the real axis [Fig.~\ref{fig_1}(d)], such that their state norm amplifies as $e^{2\gamma t}$ [Fig.~\ref{fig_1}(e)].
Surprisingly, despite the lack of any obvious localization mechanism, their eigenstate profiles becomes \emph{perfectly} localized within a thin strip along the lattice diagonal [Figs.~\ref{fig_1}(b2) and \ref{fig_1}(f)]. 
Importantly, because this is the eigenstate with the largest $\Im E > 0$,
and that $e^{-iHt}$ amplifies each eigenstate as $e^{\Im{E} t}$, this eigenstate emerges as the long-time steady state for every initial state overlapping with it [Fig.~\ref{fig_1}(e)]. Extending across the entire diagonal, we call it the \emph{splash} state.

\paragraph{General mechanism behind splash states}
In general, the splash state can be formed by the imposition of an antisymmetric non-Hermitian two-site perturbation $V$ onto a real Hermitian lattice $H_0$. Concretely, we take the perturbation $V$ to be given by
\begin{equation}
    V = 2\delta(\dyad{p}{q}-\dyad{q}{p}),
    \label{eq:V}
\end{equation}
where $q$ and $p$ denote the two sites of the bond. Indeed, a rescaling of the eigenstates turns the reversed bond of Fig.~\ref{fig_1}(b2) into precisely $H_0+V$ up to $\order{\delta^2}$, with $H_0$ the Hermitian square lattice [End Matter Eq.~\eqref{eq:SHS}]. To perform degenerate perturbation theory on a level of $H_0$, we require the projector $P$ onto its eigenspace. The energy changes are, to first order, the eigenvalues of the projected perturbation $\bar V\equiv PV\!P=2\delta\qty(P\lvert p\rangle\langle q\rvert P-P\lvert q\rangle\langle p\rvert P)$. Evidently, $\bar V$ acts only within the space spanned by $P\!\ket{p}$ and $P\!\ket{q}$, which we take as a (non-orthogonal) basis. Since $\bar V\!P\!\ket{p}=2\delta\qty(P_{qp}P\!\ket{p}-P_{pp}P\!\ket{q})$ and analogously for $P\!\ket{q}$, its matrix form in this basis is given by
\begin{equation}\label{eq:perturbationmatrix}
    \bar V = 2\delta\begin{pmatrix}
        P_{qp} & P_{qq} \\
        -P_{pp} & -P_{pq}
    \end{pmatrix},\qquad P_{ij}=\mel{i}{P}{j}.
\end{equation}
Since $\bar V$, like $V$, is real and antisymmetric, each level $E$ of $H_0$ will then split off a single pair $E\pm i\gamma$, with $\gamma$ determined entirely by $\bar V$. By diagonalising Eq.~\eqref{eq:perturbationmatrix}, we find that $\gamma$ is given by
\begin{equation}\label{eq:gamma}
    \gamma = \delta\sqrt{4P_{pp}P_{qq}-(P_{qp}+P_{pq})^2},
\end{equation}
which is linear in $\delta$ and hence devoid of any threshold.

It is natural to ask how the growth rate $\gamma$ can be enhanced at fixed $\delta$, for which we must increase the elements $P_{pp}$ and $P_{qq}$, i.e., the weights of the level on the two ends of the bond. One could imagine tuning $H_0$ such that its eigenstates concentrate at $p$ and $q$, creating large matrix elements of $P$. However, this fine tuning rarely happens in a clean lattice, where the translational symmetry simply selects Bloch states $\ket{k}$ to form the eigenspace of $H_0$. A nondegenerate level is moreover doomed to failure, since $P=\dyad{\psi}$ with real $\psi$ gives $P_{pp}P_{qq}=P_{pq}^2$ and hence $\gamma=0$ identically. The other route is through degeneracy, which we consider now.

\begin{figure*}
    \centering
    \includegraphics{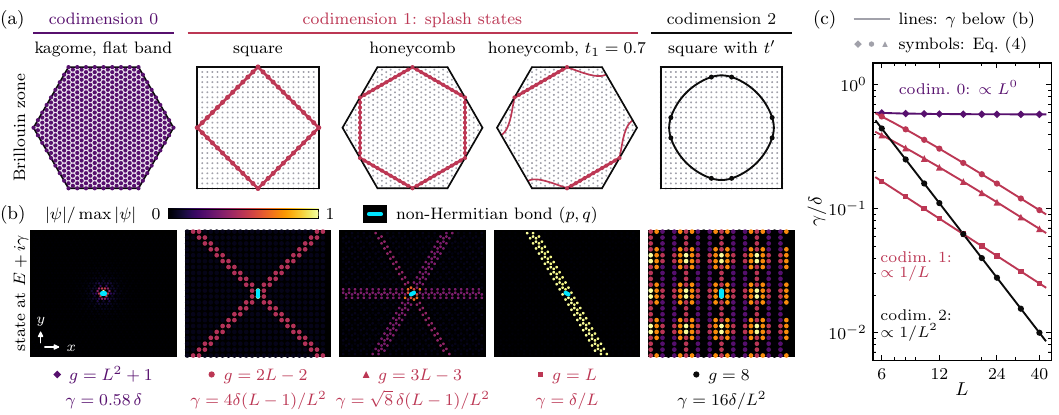}
    \caption{\textbf{Only a level of codimension one yields a splash state.} Response of one level of five lattices of $L\times L$ unit cells under periodic boundary conditions to one reversed bond (white circle), ordered as in End Matter Table~\ref{tab:codim}. (a) Equal-energy contour of the level, with the allowed momenta (grey) and the $g$ of them in the level (coloured). (b) Eigenstate $\abs{\psi}/\max\abs{\psi}$ at $E+i\gamma$, with $E$ the energy of the level. The kagome flat band ($E=-2$) has the largest $\gamma\simeq0.58\,\delta$, yet its state remains bound to the bond. Lines of momenta yield splash states along two (square, $E=0$), three (honeycomb, $E=\pm1$) or one (honeycomb with one hopping $t_1=0.7$, $E=\pm t_1$) lattice directions. Isolated momenta (square with diagonal hopping $t'=0.3$) yield an extended state. (c) $\gamma/\delta$ versus $L$ from Eq.~\eqref{eq:gamma} (symbols), in excellent agreement with the expressions of (b) (lines). Parameters used are $L=24$ and $\delta=10^{-2}$.}
    \label{fig_3}
\end{figure*}

Suppose the projector is given by a sum over $g$ Bloch states,
\begin{equation}
    P = \sum_{n=1}^g \dyad{k_n}{k_n}.
\end{equation}
Then the matrix element $P_{pp}$ is given by $\sum_{n=1}^g\langle{p}\rvert{k_n}\rangle\!\langle{k_n}\rvert{p}\rangle=\sum_{n=1}^g |\psi_{k_n}(p)|^2$, and analogously for $P_{qq}$. Since the Bloch states have a spatially uniform probability density $|\psi_{k_n}|^2 = 1/L^2$, we find that $P_{pp}= P_{qq} = g/L^2$. Thus
\begin{equation}\label{eq:gL}
\gamma\simeq\frac{2\delta g}{L^2},
\end{equation}
with equality for $P_{pq}=0$ and a smaller prefactor of order unity otherwise.

The macroscopic degeneracy therefore picks out a special eigenvalue with an imaginary part that scales as $1/L$, rather than $1/L^2$ for generic eigenvalues. While this state could a priori be of any shape, we shall see that the only possibility is a delocalised splash state occupying lines along the lattice as shown in Fig.~\ref{fig_1}, for which we first need to classify the possible degeneracies $g\propto L$.

This classification is provided by Lang's theorem~\cite{lang1965division,lang1983fundamentals}. Under periodic boundary conditions (PBCs), the allowed momenta are pairs of $L$-th roots of unity $(e^{ik_x},e^{ik_y})$, and $g$ counts those on the equal-energy contour of the level, an algebraic curve in these two variables. Such a curve contains infinitely many pairs of roots of unity, taken over all $L$, only if it contains a straight line of rational slope [Supplemental Material (SM) Sec.~\ref{sec:lang}~\cite{supp}]. On any other contour, $g$ thus stays bounded as $L\to\infty$ [Figs.~\ref{fig_3}(a) and \ref{fig_3}(c)], such that $g\propto L$ for all $L$ requires a straight line of degenerate momenta, e.g., of the form $k_x + m k_y = c$ with rational $m$ [Fig.~\ref{fig_2}(b)].

\begin{table*}[t]
\caption{\textbf{The splash state as a fundamentally distinct type of robust state} [Eqs.~\eqref{eq:gamma}, \eqref{eq:state} and \eqref{eq:kernel}].}
\label{tab:compare}
\centering
\renewcommand{\arraystretch}{1.2}
\setlength{\tabcolsep}{4pt}
\newcommand{\rr}{\raggedright}
\begin{tabular}{|p{0.105\textwidth}|p{0.23\textwidth}|p{0.17\textwidth}|p{0.16\textwidth}|p{0.16\textwidth}|p{0.115\textwidth}|}
\hline
 & \rr\textbf{Splash state} & \rr NHSE~\cite{hatano1996localization,yao2018edge,lee2019anatomy} & \rr Topological boundary modes~\cite{hasan2010colloquium} & \rr Anderson localization~\cite{anderson1958absence,abrahams1979scaling} & \rr Mott localization~\cite{mott1949basis,imada1998metal}\tabularnewline
\hline
\rr Origin & \rr one non-reciprocal bond \& level with $g\propto L$ & \rr non-reciprocity of all bonds & \rr bulk topological invariant & \rr disorder & \rr interactions\tabularnewline
\hline
\rr Threshold & \rr none, $\gamma\propto\delta$ (Eq.~\eqref{eq:gL}) & \rr none, always exponentially localised & \rr open bulk gap & \rr none in 1D, 2D & \rr finite~\cite{hirsch1985two}\tabularnewline
\hline
\rr Position & \rr lines across bulk & \rr boundary & \rr domain wall & \rr random & \rr every site\tabularnewline
\hline
\rr Localization & \rr none along line, supported on finitely many sites perpendicular to line & \rr $1/\delta$ & \rr inverse bulk gap & \rr set by the disorder & \rr lattice spacing\tabularnewline
\hline
\rr States affected & \rr Macroscopic degenerate subspace ($g\propto L$); one pair $\pm i\gamma$ per level is split off (Eq.~\eqref{eq:gamma}) & \rr all & \rr in-gap states & \rr all in 1D, 2D & \rr ground state\tabularnewline
\hline
\rr Dynamics & \rr norm grows as $e^{\gamma t}$ & \rr accumulation at the boundary & \rr protected boundary transport & \rr absence of diffusion & \rr insulating\tabularnewline
\hline
\rr Destruction & \rr splitting by more than $\gamma$ / Hermitian coupling $\abs{h}>2\delta$ & \rr periodic boundary conditions & \rr closing of gap & \rr inelastic scattering & \rr doping\tabularnewline
\hline
\end{tabular}
\end{table*}

With the degenerate momenta confined to such a line, it is possible to compute the spatial profile of the splash state. The coefficients of the eigenvector in terms of the basis $P\ket{q}$ and $P\ket{p}$ are given by the eigenvectors of Eq.~\eqref{eq:perturbationmatrix}. For example, in the case with $P_{qp}=0$, which happens in the square lattice, we would have
\begin{equation}\label{eq:state}
    \ket{\psi_{\pm}}=\frac{1}{\sqrt{2}}\left(\frac{P\ket{p}}{\sqrt{P_{pp}}}\pm i\frac{P\ket{q}}{\sqrt{P_{qq}}}\right),
\end{equation}
i.e., the two ends of the bond as seen by the level, superposed with equal weights and a relative phase of $\pm\pi/2$. The state is extended because $P\ket{p}$ is itself extended. This arises because the projector is, in the case of a single band system, the Fourier transform of the degenerate momenta, i.e., of a Dirac delta function on their line,
\begin{equation}
    \mel{\bv r}{P}{p}=\frac{1}{L^2}\sum_{k_x+mk_y=c}e^{i\bv k\cdot(\bv r-\bv r_p)}=\frac{e^{ic(x-x_p)}}{L}\,\delta_{y-y_p,\,m(x-x_p)}.
    \label{eq:kernel}
\end{equation}
where $x_p$ and $y_p$ are the coordinates of $p$, $\langle\vb{r}\rvert p\rangle\!=\!\delta_{x-x_p, y-y_p}$, and the momentum sum is of the form $k_x+mk_y=c$ due to Lang's theorem. Since the eigenvectors $\ket{\psi_{\pm}}$ are linear combinations of $P\!\ket{p}$ and $P\!\ket{q}$, they are long range splash states [Fig.~\ref{fig_2}(c)].

\paragraph{Splash States Require Codimension 1} The response can thus be classified by the codimension of the degenerate momenta (End Matter Table~\ref{tab:codim} and Fig.~\ref{fig_3}). Most strikingly, a flat band~\cite{leykam2018artificial,bergman2008band} (codimension zero), the very epitome of macroscopic degeneracy, gives the largest $\gamma\propto\delta$, and yet harbors no splash state at all. Its momenta span the entire Brillouin zone, such that the sum of Eq.~\eqref{eq:kernel} runs over a complete set of plane waves and returns $P\!\ket{p}=\ket{p}$ for a single band, which never leaves the bond. Rigorously, and for any $H_0$, $V$ is the only non-Hermitian term, such that the norm of an eigenstate $\psi$ obeys $\partial_t\langle\psi|\psi\rangle=-i\langle\psi|(V-V^\dagger)|\psi\rangle$ and can grow only through the bond, viz.
\begin{equation}
    \gamma=4\delta\,\Im[\psi^*(p)\psi(q)]\le2\delta\qty[\abs{\psi(p)}^2+\abs{\psi(q)}^2]
    \label{eq:bound}
\end{equation}
for normalized $\psi$. A growth rate $\gamma\propto\delta$ hence necessarily entails a finite fraction of the weight on the bond itself however large $L$ is, e.g., a third for the kagome flat band [Fig.~\ref{fig_3}(b)]. To first order, the right-hand side of Eq.~\eqref{eq:bound} equals $2\delta g/L^2$ [Eq.~\eqref{eq:gL}], such that the growth rate and the confinement to the bond are one and the same quantity.

Isolated momenta (codimension two) constitute the opposite extreme, with states extended in both directions but $\gamma\propto\delta/L^2$ for many levels at once, such that none is singled out. Only lines (codimension one) give both a parametrically dominant $\gamma\propto\delta/L$ and a state confined in one direction and extended in the other, as all but a fraction $\propto1/L$ of its weight escapes the bond. The square and honeycomb lattices both possess such a line at their van Hove energy, with splash states along two and three lattice directions, respectively, and along a single one once a hopping of the honeycomb lattice is reduced [Fig.~\ref{fig_3}(b)]. The splash state is thereby fundamentally distinct from the NHSE, topological boundary modes and disorder- or interaction-induced localization (Table~\ref{tab:compare}).


\paragraph{Conclusion}
This work reveals that the physics behind non-Hermitian sensitivity lies far beyond the mere strength and extent of the non-reciprocity. Specifically, a level of codimension one converts a single reversed bond into a splash state, i.e., a closed-form steady state [Eq.~\eqref{eq:state}] which spans the entire system with neither a threshold nor a localization length, and onto which every initial state converges. This is in stark contrast to the conventional NHSE, where many globally aligned bonds merely impose an envelope on the eigenstates and leave the dynamics bounded. The splash state is the non-Hermitian counterpart of a nesting instability~\cite{rice1975new,gruner1994density}, with a single bond in place of the interaction (SM Sec.~\ref{sec:nesting}~\cite{supp}).

Together, these findings establish degeneracy, rather than perturbation strength, as what governs the response to weak non-Hermiticity [Eq.~\eqref{eq:gL}]. Relying only on a straight line of degenerate momenta in a platform-agnostic manner, splash states can manifest as line-shaped steady states in non-Hermitian photonic~\cite{weidemann2020topological,liu2024localization}, mechanical~\cite{ghatak2020observation,wang2025flatband} and electrical~\cite{lee2018topolectrical,helbig2020generalized,zou2021observation,jiang2026engineering} metamaterials, as well as cold-atom quantum simulators~\cite{liang2022dynamic,li2020topological,zhao2025two} (SM Sec.~\ref{sec:atoms}~\cite{supp}). In a reciprocal circuit, a single negative-impedance converter~\cite{helbig2020generalized,zou2021observation} suffices [Eq.~\eqref{eq:V}].

\paragraph{Acknowledgments}
We acknowledge support from the Singapore Ministry of Education Academic Research Fund Tier 2 under grant nos. MOE-T2EP50224-0007 and MOE- T2EP50224-0021. J.~W.~Tan acknowledges support from the National Quantum Scholarships Scheme (Master) Scholarship of the National Quantum Office Singapore.

\let\oldaddcontentsline\addcontentsline
\renewcommand{\addcontentsline}[3]{}
\bibliography{references}
\let\addcontentsline\oldaddcontentsline

\clearpage
\onecolumngrid
\begin{center}\textbf{\large End Matter}\end{center}
\twocolumngrid
\setcounter{secnumdepth}{2}
\begingroup
\renewcommand{\addcontentsline}[3]{}\renewcommand{\addtocontents}[2]{}
\renewcommand{\section}[1]{\emsection{#1}}

\section{Derivation of the square-lattice splash state}

We walk through the general mechanism of the main text [Eqs.~\eqref{eq:V}--\eqref{eq:kernel}] for the reversed corner bond of Fig.~\ref{fig_1}, obtaining its growth rate [Fig.~\ref{fig_1}(d2)] and its profile [Fig.~\ref{fig_1}(c2)] in closed form.

\emrun{(i) Reversed bond $H_0+V$}
In the antagonistic configuration of Fig.~\ref{fig_1}(a), every bond joins an odd and an even coordinate, with its arrow pointing towards the latter. Its non-reciprocity is hence removed altogether by the rescaling $S\ket{x,y}=e^{\delta(\epsilon_x+\epsilon_y)}\ket{x,y}$, with $\epsilon_x=1$ ($0$) for even (odd) $x$, as each hopping $e^{\pm\delta}$ of Eq.~\eqref{eq:H} is compensated by the ratio $e^{\mp\delta}$ of the factors of its two sites, leaving $S^{-1}HS=H_0$ with $H_0$ the Hermitian square lattice. Reversing a bond, whose arrow then points from site $q$ to site $p$, swaps its two hoppings but not the factors of $S$, which hence no longer cancel its asymmetry but double such that.
\begin{equation}
    S^{-1}HS=H_0+a\dyad{p}{q}+b\dyad{q}{p}\simeq H_0+V,
    \label{eq:SHS}
\end{equation}
with $a=e^{2\delta}-1$, $b=e^{-2\delta}-1$ and $V$ of Eq.~\eqref{eq:V} to leading order, where $p=(1,1)$ and $q=(1,2)$ for the corner bond of Fig.~\ref{fig_1}(b2). Being a similarity transformation, the rescaling leaves the spectrum intact and the eigenstates unchanged up to $\order{\delta}$.

\emrun{(ii) Degenerate level}
Under OBCs, $H_0$ is diagonalized by the standing waves $\psi_{mn}(\bv r)=\tfrac{2}{L+1}\sin k_mx\,\sin k_ny$ with energies $E_{mn}=2\cos k_m+2\cos k_n$, where $k_m=m\pi/(L+1)$ and $m,n=1,\dots,L$. The energy vanishes for $k_m+k_n=\pi$, i.e., for the single $n=L+1-m$ belonging to each $m$. The level $E=0$ hence comprises $g=L$ states on the straight line $k_x+k_y=\pi$ [Fig.~\ref{fig_2}(b)], whereas a generic level is merely two-fold degenerate through $E_{mn}=E_{nm}$.

\emrun{(iii) Projector}
Since $\sin k_{L+1-m}y=-(-1)^y\sin k_my$, summing $\psi_{mn}(\bv r)\psi_{mn}(\bv r_p)$ over the $L$ states of the level yields
\begin{align}
    \mel{\bv r}{P}{p}&=\frac{4(-1)^{y+y_p}}{(L+1)^2}\sum_{m=1}^{L}\,\prod_{u=x,y,x_p,y_p}\!\!\sin k_mu\nonumber\\
    &=\frac{(-1)^{y+y_p}}{2(L+1)}\sum_{\sigma,\tau=\pm1}\!\!\sigma\tau\qty(\delta_{x-y,\,\sigma x_p-\tau y_p}+\delta_{x+y,\,\sigma x_p+\tau y_p}),
    \label{eq:Popen}
\end{align}
with the Kronecker deltas taken modulo $2(L+1)$. The second line follows because the product of four sines is a sum of eight cosines $\cos k_mj$ with integer $j=(x\mp y)-(\sigma x_p\mp\tau y_p)$, each of which sums to $L+1$ if $j$ is a multiple of $2(L+1)$ and to zero otherwise, up to a constant which cancels among the eight. Equation~\eqref{eq:Popen} is none other than Eq.~\eqref{eq:kernel} for the two diagonals through $p$, with three mirror images of $p$ reflecting them at the open boundaries, as in the method of images. For the corner site $p=(1,1)$, it gives a staggered amplitude of magnitude $1/(L+1)$ on the main diagonal and $1/[2(L+1)]$ on its two second neighbors $x-y=\pm2$, enhanced by a factor $3/2$ at the two corners, and vanishes identically elsewhere, while $P\ket{q}$ likewise occupies the diagonals $x-y=\pm1$ and $\pm3$.

\emrun{(iv) Growth rate}
Setting $\bv r=p$ and $\bv r=q$ in Eq.~\eqref{eq:Popen} gives $P_{pp}=3/[2(L+1)]$, $P_{qq}=1/(L+1)$ and $P_{pq}=0$, the latter because $p$ and $q$ belong to different sublattices. The projected perturbation of Eq.~\eqref{eq:perturbationmatrix} hence becomes purely off-diagonal,
\begin{equation}
    \bar V=\frac{2\delta}{L+1}\begin{pmatrix}0&1\\-\tfrac32&0\end{pmatrix},\qquad\gamma=2\delta\sqrt{P_{pp}P_{qq}}=\frac{\sqrt6\,\delta}{L+1},
    \label{eq:gammasq}
\end{equation}
with $\pm i\gamma$ the pair of Fig.~\ref{fig_1}(d2), which is linear in $\delta$ and hence without threshold [SM Fig.~\ref{fig_trends}(a)~\cite{supp}]. As a site off the two main diagonals has $P_{pp}=1/(L+1)$ instead, $\gamma(L+1)/\delta=2$, $\sqrt6$ or $3$ for a bond with none, one or both ends on a main diagonal.

\emrun{(v) Profile}
By Eq.~\eqref{eq:state}, the splash state $\psi_\pm(\bv r)=[\mel{\bv r}{P}{p}/\sqrt{P_{pp}}\pm i\mel{\bv r}{P}{q}/\sqrt{P_{qq}}]/\sqrt2$ occupies the seven diagonals $\abs{x-y}\le3$ and no others, with total weights $(L+\tfrac52)/[3(L+1)]$, $(L+5)/[4(L+1)]$, $(L-2)/[6(L+1)]$ and $(L-3)/[4(L+1)]$ for $\abs{x-y}=0$, $1$, $2$ and $3$, independently of $\delta$ [SM Fig.~\ref{fig_trends}(c)~\cite{supp}]. On the main diagonal, the density $\abs{\psi_\pm}^2=1/[3(L+1)]$ is identical on every site but the two corners, which manifests the absence of any localization length. Corrections are of relative order $\delta^2$, namely $0.4\,\delta^2$ for $\gamma$ and $0.7\,\delta^2$ for the overlap with Eq.~\eqref{eq:state}.

\emrun{(vi) Periodic boundaries}
Under PBCs with even $L$, Bloch states replace the standing waves, and the level $E=0$ comprises the two lines $k_x\pm k_y=\pi$, which share the momenta $(\pi,0)$ and $(0,\pi)$, such that $g=2L-2$ [Fig.~\ref{fig_2}(b)]. Each line contributes Eq.~\eqref{eq:kernel}, and for $p$ at the origin
\begin{equation}
    \mel{\bv r}{P}{p}=\frac{(-1)^{y}}{L}\qty(\delta_{x,y}+\delta_{x,-y})-\frac{(-1)^{x}+(-1)^{y}}{L^2},
    \label{eq:Pperiodic}
\end{equation}
with the Kronecker deltas taken modulo $L$. This projection is the cross of Fig.~\ref{fig_2}(c), up to a staggered background from the two shared momenta. The resulting $P_{pp}=g/L^2$ yields $\gamma=4\delta(L-1)/L^2$ [Eq.~\eqref{eq:gL}], the solid line of Fig.~\ref{fig_2}(d).
\begin{table}[t]
\caption{Response of a level of $H_0$ to one non-reciprocal bond [Eqs.~\eqref{eq:state} and \eqref{eq:gL}, Fig.~\ref{fig_3}], by the codimension of its momenta.}
\label{tab:codim}
\begin{ruledtabular}
\begin{tabular}{llll}
Codimension & $g$ & $\gamma$ & State at $E+i\gamma$\\
\hline
0: flat band & $\propto L^2$ & $\propto\delta$ & bound to the bond\\
1: straight line & $\propto L$ & $\propto\delta/L$ & splash state\\
2: isolated points & $\order{1}$ & $\propto\delta/L^2$ & extended, none singled out\\
\end{tabular}
\end{ruledtabular}
\end{table}

\section{Breakdown of splash states from violated conditions}

First, $H_0$ must possess a level whose momenta lie on a straight line, such that $g\propto L$ (Table~\ref{tab:codim}), or else a threshold in $\delta$ is restored [SM Fig.~\ref{fig_trends}(a)~\cite{supp}]. Second, both ends of the bond must carry weight in this level, i.e., $4P_{pp}P_{qq}>(P_{qp}+P_{pq})^2$ in Eq.~\eqref{eq:gamma}, for which a single zero mode does not suffice. Third, the two hoppings of the bond must lie on either side of the unperturbed one, as a Hermitian coupling $h$ on the reversed bond reduces the growth rate to $\gamma\sqrt{1-(h/2\delta)^2}$, which vanishes at an EP for $\abs{h}=2\delta$ [Fig.~\ref{fig_3}(d)]. Fourth, imperfections must not split the level by more than about $\gamma$ [Fig.~\ref{fig_3}(d)].

\emrun{A degeneracy $g\propto L$}
Without it, Table~\ref{tab:codim} applies, as exemplified by the $12\times13$ lattice under OBCs, which has no level $E=0$. Its spectrum stays exactly real for a reversed corner bond up to $\delta=0.0245$, where two neighbouring levels coalesce at an EP, i.e., a threshold is restored [SM Fig.~\ref{fig_trends}(a)~\cite{supp}].

\emrun{Both ends of the bond in the level}
Equation~\eqref{eq:gamma} requires $P_{pp}P_{qq}>P_{pq}^2$, which a single state can never satisfy. Indeed, the $11\times13$ lattice under OBCs has a single zero mode, which lives on one sublattice, and its spectrum stays real, whereas the two zero modes of the $11\times14$ lattice suffice, with $\gamma=5.0\times10^{-4}$ for $\delta=10^{-2}$ as given by Eq.~\eqref{eq:gamma}.

\emrun{A predominantly anti-Hermitian bond}
For arbitrary deviations $a$ and $b$ of the two hoppings, i.e., $V=a\dyad{p}{q}+b\dyad{q}{p}$, the steps leading to Eq.~\eqref{eq:perturbationmatrix} give $E^2=ab\,P_{pp}P_{qq}$ when $P_{pq}=0$, with $E$ measured from the level, such that a complex pair requires $ab<0$. With a Hermitian coupling $h$ on the reversed bond, i.e., hoppings $1+h\pm2\delta$, the growth rate is $\gamma\sqrt{1-(h/2\delta)^2}$, and the pair merges on the real axis at an EP for $\abs{h}=2\delta$~\cite{bender1998real} [Fig.~\ref{fig_3}(d)].

\emrun{A level split by less than $\gamma$}
On-site disorder drawn uniformly from $[-W,W]$ reduces $\gamma$ by less than $2\%$ for $W=\gamma$, by $10\%$ to $15\%$ for $W=3\gamma$ and by about $60\%$ for $W=10\gamma$ ($L=16$ and $24$). A diagonal hopping $t'$ reduces $\gamma$ by more than half once $t'$ exceeds $\gamma$ [Fig.~\ref{fig_3}(d) and SM Fig.~\ref{fig_5}(b)~\cite{supp}].

\begin{figure}[t]
    \centering
    \includegraphics{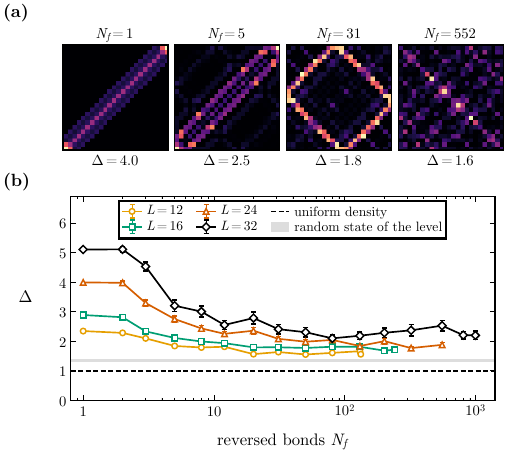}
    \caption{\textbf{Robustness of the splash state against further reversed disorder.} (a) Steady-state density $\abs{\psi}^2$ of typical $L=24$ lattices in which the corner bond and $N_f-1$ randomly chosen further bonds are reversed, revealing that it remains on closed diagonal orbits. (b) Inverse participation ratio over diagonals $\Delta$ [Eq.~\eqref{eqn:delta}] versus $N_f$, saturating above both $\Delta=1$ of a uniform density (dashed) and $\Delta\simeq1.3$ to $1.4$ of a random state of the level $E=0$ (grey). Error bars represent the standard error over $96$ random configurations ($48$ for $L=32$). $\delta=10^{-2}$ was used.}
    \label{fig_4}
\end{figure}

\section{Robustness of splash states against further reversed bonds}

We here substantiate the statement of the main text that further reversed bonds merely redistribute the splash state among the lattice diagonals (Fig.~\ref{fig_4}). $N_f$ reversed bonds $(p_a,q_a)$ each contribute one term of Eq.~\eqref{eq:V}, such that within the level
\begin{equation}
    \bar V=2\delta\sum_{a=1}^{N_f}\pm\qty(P\dyad{p_a}{q_a}P-P\dyad{q_a}{p_a}P),
    \label{eq:multibond}
\end{equation}
where the sign is fixed by the original direction of bond $a$. This projected perturbation is real and antisymmetric, of rank at most $2N_f$, and its eigenvalues $\pm i\gamma$ are the first-order growth rates. First, the steady state never leaves the level, retaining more than $99\%$ of its weight there for $L=24$ and $\delta=10^{-2}$ even when half of all bonds are reversed. Second, bond $a$ acts only through $P\ket{p_a}$ and $P\ket{q_a}$, which are confined to the closed diagonal orbits of Eq.~\eqref{eq:Popen}, visible in Fig.~\ref{fig_4}(a). Two reversed bonds therefore hybridize only if an end of one lies on an orbit of the other. Dilute bonds thus act independently, each supporting a splash state of its own, while denser ones hybridize and increase $\gamma$ on average, up to $\gamma\simeq18\,\delta/(L+1)$ for $L=24$ when half of all bonds are reversed.

To quantify the redistribution, let $w_\pm(c)$ be the weight of the normalized steady state on the diagonal $x\mp y=c$, and define
\begin{equation}
    \Delta=\frac{3L}{4}\sum_c\qty[w_+(c)^2+w_-(c)^2],\quad
    w_\pm(c)=\!\!\sum_{x\mp y=c}\!\!\abs{\psi(x,y)}^2,
    \label{eqn:delta}
\end{equation}
which is an inverse participation ratio over diagonals rather than sites, normalized such that $\Delta=1+1/(2L^2)\simeq1$ for a uniform density. For comparison, the single splash state has $\Delta=4.0$ at $L=24$, and a random state of the level $\Delta=1.3$. In Fig.~\ref{fig_4}(b), $\Delta$ decreases as the first ten or so bonds are added and then saturates, at $1.6$ for $L=12$ and $2.3$ for $L=32$. The steady state thus becomes neither uniform nor a random state of its level, but remains concentrated on diagonal orbits. Such concentration is in sharp contrast to the NHSE in disordered lattices~\cite{claes2021skin}, where randomly oriented non-reciprocity localizes the eigenstates at irregular positions~\cite{longhi2025erratic}.

\endgroup

\supplement{Supplemental Material:\\\paperTitle}

\tableofcontents
\section{Lang's theorem -- degeneracies that grow with system size}
\label{sec:lang}
This section substantiates the statement of the main text that a degeneracy growing with $L$ requires a straight line of degenerate momenta, which underlies End Matter Table~\ref{tab:codim} and Fig.~\ref{fig_3}. Lang's theorem~\cite{lang1965division,lang1983fundamentals} restricts the form of a curve that passes through infinitely many points whose coordinates are roots of unity. The theorem was formulated by Lang as a conjecture for the more general case of coordinates in the division group of a finitely generated group, and proved for roots of unity by Ihara, Serre and Tate, whose proofs are given in Ref.~\cite{lang1965division}. In the form we need, it reads
\begin{Theorem}
    Let $f(X,Y)=0$ be an absolutely irreducible curve in the plane passing through the multiplicative origin, i.e.,~$f(1,1)=0$. If there exist infinitely many pairs of roots of unity $x,y$ such that $f(x,y)=0$, then the curve is a group, whence $f$ is a polynomial of type $aX^m+bY^n$ or $X^mY^n+c$.
\end{Theorem}
Here the roots of unity may be of any order. On an $L\times L$ lattice under PBCs, the allowed momenta are $\bv k=2\pi(j_x,j_y)/L$ with integer $j_x$ and $j_y$, i.e., the points $(X,Y)=(e^{ik_x},e^{ik_y})$ whose coordinates are both $L$-th roots of unity. The equal-energy contour of a level at energy $E$ is the curve $f(X,Y)=0$, with $f$ the dispersion minus $E$, or $\det[H_0(\bv k)-E]$ for several bands, multiplied by a monomial such that it is a polynomial. The degeneracy $g$ of the level is then given by the number of allowed momenta lying on this curve.

The theorem classifies the curves, not the lattices of a given size. For any single $L$, there are of course only finitely many allowed momenta. The infinitely many points of the theorem refer to the union over all $L$, which is the relevant set for the dependence of $g$ on $L$. If an irreducible factor of $f$ passes through infinitely many points of this union, the theorem (applied after dividing $X$ and $Y$ by the coordinates of one such point, which are themselves roots of unity) states that the factor is of the form $X^mY^n=\zeta$ or $X^m=\zeta Y^n$ with a root of unity $\zeta$. In terms of momenta, this is a straight line $mk_x\pm nk_y=\mathrm{const}$ of rational slope, on which the number of allowed momenta grows in proportion to $L$ for the compatible sizes. Any other factor passes through finitely many such points altogether, such that its contribution to $g$ remains bounded however large $L$ is. A flat band, for which $f$ vanishes identically, is the only way to exceed $g\propto L$, which completes the three rows of End Matter Table~\ref{tab:codim}.

The square lattice illustrates both cases: With the dispersion
$X+X^{-1}+Y+Y^{-1}$, the level $E=0$ has
\begin{equation}
    XY\qty(X+X^{-1}+Y+Y^{-1})=(X+Y)(1+XY),
\end{equation}
which factorizes into the two lines $k_x-k_y=\pi$ and $k_x+k_y=\pi$ of Fig.~\ref{fig_2}(b), with $g=2L-2$ for even $L$. For a level at $E\neq0$, the polynomial $XY\qty(X+X^{-1}+Y+Y^{-1}-E)$ is irreducible, since its discriminant with respect to $X$, $[Y^2-(E+2)Y+1][Y^2-(E-2)Y+1]$, is a perfect square only for $E=0$. Being not of the above form, it leaves $g$ bounded, and numerically we find $g\le8$ for all $L\le48$, the eight momenta being related by the symmetries of the lattice, except for accidental degeneracies $g=12$ or $16$ at $L=12,24,30,36,42$ and $48$. Their growth rates lie at $2\delta g/L^2$ [Eq.~\eqref{eq:gL}] and hence remain below that of the splash state for all $L$ [Fig.~\ref{fig_2}(d)]. With a diagonal hopping $t'=0.3$, no contour contains a straight line, and all levels have $g\le8$ [Figs.~\ref{fig_3}(a) and \ref{fig_3}(c)].

\section{Quantitative trends of splash states vs.\ the NHSE}
\label{sec:trends}

\begin{figure}[h!]
    \centering
    \includegraphics[width=237.6pt]{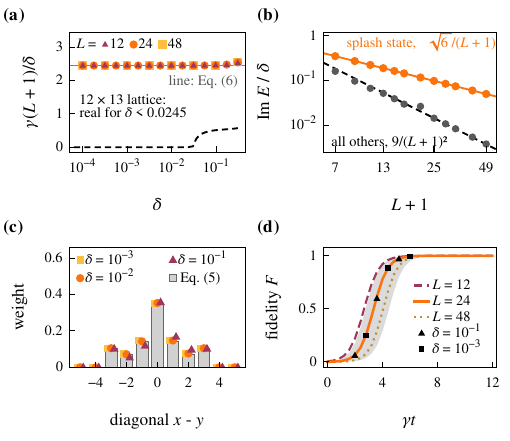}
    \caption{\textbf{Splash state response being $\delta$-independent profile.} Exact diagonalization of Eq.~\eqref{eq:H} for the reversed corner bond. (a) $\gamma(L+1)/\delta$ versus $\delta$ (symbols), following End Matter Eq.~\eqref{eq:gammasq} (line) with no threshold, unlike the $12\times13$ lattice without the level, whose spectrum is real for $\delta<0.0245$ (dashed, scaled with $L=12$). (b) $\gamma$ (orange) following End Matter Eq.~\eqref{eq:gammasq} (solid) versus $L$, whereas the largest $\Im E$ of all other states (grey) follows $9\delta/(L+1)^2$ (dashed). (c) Weight of the steady state on the diagonals $x-y$ for three $\delta$ (symbols), in excellent agreement with Eq.~\eqref{eq:state} (bars). (d) Median overlap $F$ of the evolved state with the splash state over $200$ random initial states ($100$ for $L=48$), revealing convergence within a few $\gamma^{-1}$ (black symbols for $\delta=10^{-1}$ and $10^{-3}$ at $L=24$, band for $10\%$ to $90\%$ of the initial states at $L=24$). Parameters used are $\delta=10^{-2}$ in (b) and (d), and $L=24$ in (c).}
    \label{fig_trends}
\end{figure}

We quantify the comparison of Figs.~\ref{fig_1}(b)--\ref{fig_1}(d) through the trends of Fig.~\ref{fig_trends}.

For the single reversed bond, $\gamma$ follows End Matter Eq.~\eqref{eq:gammasq} to within $0.4\%$ for $\delta\le0.1$, with no threshold [Fig.~\ref{fig_trends}(a)]. It decreases as $1/(L+1)$, whereas the largest $\Im E$ of all other states, which stems from the two-fold levels $E_{mn}=E_{nm}$, follows $9\delta/(L+1)^2$. Their ratio grows with $L$, from $5$ for $L=16$ to $13$ for $L=48$ [Fig.~\ref{fig_trends}(b), with an outlier at $L=20$ from an accidental four-fold level]. The weights on the diagonals $\abs{x-y}\le3$ agree with the closed forms of step (v) of the End Matter to within $0.3\,\delta$, with less than $10^{-6}$ of the weight outside them even for $\delta=0.1$ [Fig.~\ref{fig_trends}(c)]. Half of all random initial states have reached $F=0.99$ at $\gamma t=5.8$ for $L=24$ regardless of $\delta$, and at $\gamma t=5.3$ and $6.4$ for $L=12$ and $48$ [Fig.~\ref{fig_trends}(d)]. The convergence time is hence set by $\gamma^{-1}\propto L/\delta$, up to a term $\ln L$ from the initial overlap.

For reversed rows and columns, by contrast, a rescaling $S$ as in End Matter Eq.~\eqref{eq:SHS} persists, now with the skin envelope $e^{\delta(x+y)}$ in place of the alternating factors, such that the spectrum is exactly real for any number of them and any $\delta$. For $\delta=10^{-2}$, the norm then stays within $10\%$ of its initial value for each of $200$ random initial states even in the aligned configuration [Fig.~\ref{fig_1}(e)]. There, the density varies across the lattice only by a factor of order $e^{4\delta(L-1)}\approx2.5$, with $9\%$ of it on the $6\times6$ sites at the corner [Fig.~\ref{fig_1}(c1)], and contracts into the corner only for $\delta\gtrsim1/L$ ($87\%$ for $\delta=0.2$).

\section{Origin of splash states: non-Hermitian nesting instability}
\label{sec:nesting}

The level $E=0$ of the square lattice is the textbook case of perfect nesting, as its Fermi surface $\abs{k_x\pm k_y}=\pi$ consists of straight segments mapped onto each other by $\bv Q=(\pi,\pi)$ [Fig.~\ref{fig_2}(b)]. In a metal, the susceptibility at $\bv Q$ then diverges, such that the Stoner criterion, i.e., interaction times susceptibility equal to unity, is met by an arbitrarily weak interaction~\cite{overhauser1962spin,rice1975new,hirsch1985two,schulz1987superconductivity,gruner1994density}. A density wave then forms, and we shall show that the splash state obeys a criterion of precisely this form.

\emrun{Criterion}
Since the reversed bond is a perturbation of rank two~\cite{koster1954wave}, its eigenstates follow exactly from the Green's function $G_{ij}=\sum_n\psi_n(i)\psi_n(j)/(E-E_n)$ of $H_0$, with $\psi_n$ and $E_n$ its real eigenstates and eigenvalues. For the exact perturbation $a\dyad{p}{q}+b\dyad{q}{p}$ of End Matter Eq.~\eqref{eq:SHS}, the eigenvalue equation is solved by $\psi(\bv r)=a\,\psi(q)\,G_{\bv rp}+b\,\psi(p)\,G_{\bv rq}$, which at $\bv r=p$ and $\bv r=q$ yields the exact condition
\begin{equation}
    \qty(1-a\,G_{qp})\qty(1-b\,G_{pq})=ab\,G_{pp}G_{qq},
    \label{eq:secular}
\end{equation}
in agreement with exact diagonalization to machine precision. For a bond between different sublattices of a bipartite lattice, Eq.~\eqref{eq:secular} at $E=i\gamma$ reads
\begin{equation}
    4\sinh^2\!\delta\,\qty[\chi_p\chi_q-K(1-K)]=1,\quad
    \chi_s=\sum_n\frac{\gamma\,\abs{\psi_n(s)}^2}{\gamma^2+E_n^2},
    \label{eq:criterion}
\end{equation}
with $K=\sum_n\psi_n(p)\psi_n(q)E_n/(\gamma^2+E_n^2)$, which reduces to $2\delta\sqrt{\chi_p\chi_q}=1$ for small $\delta$. Here $\chi_s$, which is $\pi$ times the local density of states at $E=0$ broadened by $\gamma$, plays the role of the susceptibility, and $\delta$ that of the interaction. For a site of the $L\times L$ lattice under PBCs,
\begin{equation}
    \chi_s(\gamma)\simeq
    \begin{cases}
    g/(L^2\gamma), & \gamma\ll1/L,\\[2pt]
    \frac{1}{2\pi}\ln\frac{16}{\gamma}, & \gamma\gg1/L.
    \end{cases}
    \label{eq:chi}
\end{equation}
Below the level spacing, only the $g=2L-2$ states on the nested lines contribute, as a pole. Above it, the sum over all states turns into an integral, which gives the logarithm of the van Hove singularity~\cite{vanhove1953occurrence}. Since $\chi_p\chi_q$ diverges as $\gamma\to0$, Eq.~\eqref{eq:criterion} has a solution for arbitrarily small $\delta$, i.e., there is no threshold, and the pole gives $\gamma=2\delta g/L^2$ [Eq.~\eqref{eq:gL}]. Without a degenerate level, or with a single zero mode, which enters only one of $\chi_p$ and $\chi_q$, the product stays bounded, restoring a threshold.

\begin{figure}[h!]
    \centering
    \includegraphics{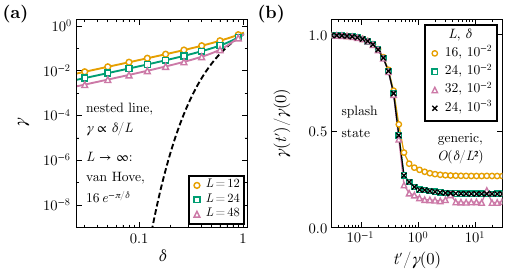}
    \caption{\textbf{Non-Hermitian nesting instability behind the splash state, with a threshold restored by imperfect nesting.} Square lattice under PBCs with one reversed bond. (a) Growth rate $\gamma$ versus $\delta$ from exact diagonalization (symbols), in excellent agreement with Eq.~\eqref{eq:criterion} (solid lines). Its limit $L\to\infty$ (dashed), where only the van Hove logarithm of Eq.~\eqref{eq:chi} remains, gives $\gamma\simeq16e^{-\pi/\delta}$. (b) Imperfect nesting from a diagonal hopping $t'$: $\gamma(t')$, in units of $\gamma(0)=4\delta(L-1)/L^2$, follows a single curve for all $L$ and $\delta$ shown, and collapses to the $\order{\delta/L^2}$ of a generic lattice once $t'$ is comparable to $\gamma(0)$. Parameters used are $L=12$, $24$ and $48$ in (a), and as indicated in (b).}
    \label{fig_5}
\end{figure}

\emrun{Role of the degenerate line}
The logarithm alone, which is all that remains if $L\to\infty$ at fixed $\delta$, gives $\gamma\simeq16e^{-\pi/\delta}$, the counterpart of the exponentially small gap of a weak-coupling instability~\cite{cooper1956bound,schulz1987superconductivity}. The degenerate line contributes a pole instead, through which, as in the Cooper problem~\cite{cooper1956bound}, a single collective state splits off by $g$ times the coupling $2\delta/L^2$ of each state. This pole promotes the response to first order in $\delta$ [Fig.~\ref{fig_5}(a)], and dominates up to exponentially large sizes $L\sim e^{\pi/\delta}$.

\emrun{Consequences}
Several inequivalent nesting vectors, which on the kagome and honeycomb lattices at van Hove filling lead to competing orders~\cite{kiesel2013unconventional,wang2013competing,nandkishore2012chiral,neupert2022charge}, yield the three-fold splash state of Fig.~\ref{fig_3}(b). Moreover, a diagonal hopping $t'$ spreads the nested states over an energy width of order $t'$, which cuts off the pole of Eq.~\eqref{eq:chi}, and $\gamma$ collapses once $t'$ becomes comparable to it [Fig.~\ref{fig_5}(b)]. Imperfect nesting thus restores a threshold $\delta\sim t'L$, as for a density wave~\cite{gruner1994density}.

\section{Realization on topolectrical circuits}
\label{sec:circuit}

This section realizes a splash state on a circuit diagram. In the Conclusion section it was stated that a single negative-impedance converter suffices to create a splash state. Such a converter realizes the anti-Hermitian bond $V$ of Eq.~\eqref{eq:V} exactly, rather than the bond $e^{\pm\delta}$ of Eq.~\eqref{eq:H}, and all comparisons below are hence made with $H_0+V$ at the same $\delta$. We consider the $11\times11$ square lattice under OBCs with the corner bond of Fig.~\ref{fig_1}, and the $10\times10$ honeycomb lattice under PBCs with one reduced hopping $t_1=0.7$ [Fig.~\ref{fig_3}(b)]. Simulating each complete circuit with the circuit simulator SPICE, we test how well the splash state and its splitting survive the non-idealities of the operational amplifier (op amp) and the tolerances of all components (Fig.~\ref{fig_S_circuit}).

\subsection{A single negative-impedance converter as the non-reciprocal bond}

A circuit realizes a tight-binding Hamiltonian through its Laplacian, which relates the currents injected into the nodes to the node voltages~\cite{lee2018topolectrical}. Writing the voltages as $\Re[U_ae^{i\omega t}]$, as in SPICE, this relation reads $\bv I=J(\omega)\bv U$, in which each hopping $t_{ab}$ of $H_0$ is realized by a capacitor $t_{ab}C$ between the nodes $a$ and $b$. Each node $a$ is moreover grounded through the branch $Y_g$ of Fig.~\ref{fig_S_circuit}, which consists of an inductor $L_g$ with series resistance $r=\omega_0L_g/Q$, a resistor $R_g$ and a capacitor $C_{g,a}$. The latter brings the total capacitance of every node to the same value $C_\Sigma$, i.e., $C_{g,a}=C_\Sigma-z_aC$ with $z_a=\sum_bt_{ab}$. In the absence of losses, $iJ/(\omega C)=H_0$ then holds at the frequency $\omega_0=1/\sqrt{L_gC_\Sigma}$, where the inductance cancels this uniform capacitance~\cite{lee2018topolectrical}.

The non-reciprocal bond is a negative-impedance converter with current inversion (INIC)~\cite{helbig2020generalized,zou2021observation}, connected in parallel with the capacitor of the bond $(p,q)$, which in the honeycomb lattice is a bond of unit hopping [Fig.~\ref{fig_S_circuit}(b)]. It consists of an op amp, a capacitor $C_n$ and two feedback impedances $Z_j$, each a resistor $R_j$ in parallel with a capacitor $C_j$. For an ideal op amp and matched feedback, $Z_1=Z_2$, i.e., $R_1=R_2$ and $R_1C_1=R_2C_2$, the INIC adds
\begin{equation}
    J_{\rm INIC}=i\omega C_n\begin{pmatrix}1&-1\\1&-1\end{pmatrix}
    \label{eq:JINIC}
\end{equation}
to the block $(p,q)$ of $J$. Unlike a capacitor, whose two rows are opposite, the INIC has equal rows, i.e., it draws the same current from $q$ as from $p$, and its off-diagonal part is hence antisymmetric. Its diagonal is cancelled by lowering $C_{g,p}$ and raising $C_{g,q}$ by $C_n$ [orange in Figs.~\ref{fig_S_circuit}(a) and \ref{fig_S_circuit}(b)], such that, to first order in $1/Q$,
\begin{equation}
    H\equiv\qty[\frac{iJ(\omega_0)}{\omega_0C}]^*=H_0+V-i\Gamma_0,
    \label{eq:Hcircuit}
\end{equation}
with $\delta=C_n/(2C)$ and the uniform loss $\Gamma_0=C_\Sigma/(QC)+1/(\omega_0CR_g)$. The circuit thus realizes $H_0+V$ of Eq.~\eqref{eq:V} up to $\Gamma_0$, which shifts all eigenvalues equally, such that its eigenstates, the splash state included, are none other than those of $H_0+V$. Note that the complex conjugation converts the circuit convention, in which a loss enters $iJ/(\omega_0C)$ as $+i$, into that of the main text, where $\Im E>0$ signifies growth.

We simulate the complete netlist in ngspice~47, with the macromodel of the OPA1611 op amp (Texas Instruments) at a supply of $\pm15$~V. The components are $C=10$~nF, $L_g=100~\mu$H, $Q=100$, $C_n=4.7$~nF, i.e., $\delta=0.235$, $R_{1,2}=1$~k$\Omega$ and $C_{1,2}=150$~pF. The total node capacitance is $C_\Sigma=4C$ for the square lattice and $C_\Sigma=2.7C+C_n$ for the honeycomb lattice, whose reduced hopping is a $7$~nF capacitor, such that $f_0=\omega_0/2\pi=79.6$ and $89.4$~kHz, respectively. With $R_g=3.3$ and $4.7$~k$\Omega$, the uniform loss is then $\Gamma_0=0.101$ and $0.070$. We use a linearized ac analysis, which includes the open-loop gain, phase and output impedance of the op amp but not its nonlinear limits, such as output saturation. Since such an analysis returns a solution even for an unstable circuit, we check the stability of the INIC loop separately, by Middlebrook's double injection~\cite{middlebrook1975measurement} with the lattice attached. The resulting phase margins are $58.6^\circ$ and $58.7^\circ$ for the square and honeycomb lattices.

\subsection{Reconstructing the spectrum from impedance measurements}

Since the splash state is an eigenstate, rather than the voltage profile of a single drive, we reconstruct the Hamiltonian itself from the simulated circuit. A unit ac current injected into node $b$ at $\omega_0$ yields, through the amplitudes and phases of all node voltages, the column $b$ of the impedance matrix $J^{-1}$. After all $N$ injections, inverting this matrix gives $J$ and hence $H$ [Eq.~\eqref{eq:Hcircuit}], with eigenvalues $E_n$, from which we remove the uniform loss as $\Gamma_0=-N^{-1}\sum_a\Im H_{aa}$. This estimate requires no knowledge of $Q$ or $R_g$ but is exact only for a loss that is equal on all nodes. The remaining centered splitting $\gamma_{\rm m}=\max_n\Im E_n+\Gamma_0$ [Fig.~\ref{fig_S_circuit}(e)] is compared with the growth rate $\gamma_{\rm ED}$ of the splash state $\psi_+$ of $H_0+V$ at the same $\delta$, obtained by exact diagonalization.

Note that the centered splitting characterizes the circuit at a single frequency, and is not a growth rate of the circuit itself. Near $\omega_0$ and for weakly dispersive losses, an eigenvalue $E$ of $H$ with $\Re E\approx0$ corresponds to a natural mode growing at the rate $\sigma\simeq\omega_0C\Im E/(2C_\Sigma)$, which is positive for the splash state only if $\gamma_{\rm m}>\Gamma_0$. For the values above, $\gamma_{\rm m}<\Gamma_0$ in both lattices, such that all natural modes decay and the splash state appears as the least-damped mode [Fig.~\ref{fig_S_circuit}(e)]. Its eigenstate $\psi$, of largest $\Im E_n$, is compared with $\psi_+$ through the amplitude overlap
\begin{equation}
    \mathcal{O}=\frac{\qty(\sum_a\abs{\psi(a)}\abs{\psi_+(a)})^2}{\sum_a\abs{\psi(a)}^2\sum_a\abs{\psi_+(a)}^2}.
    \label{eq:overlap}
\end{equation}
Since $\mathcal{O}$ discards the phases of both states, $\mathcal{O}>0.9$ indicates only that the amplitude profile of the splash state is preserved, not the complex state.

\subsection{Splash state under component tolerances}

\begin{figure*}
    \centering
    \includegraphics[width=\linewidth]{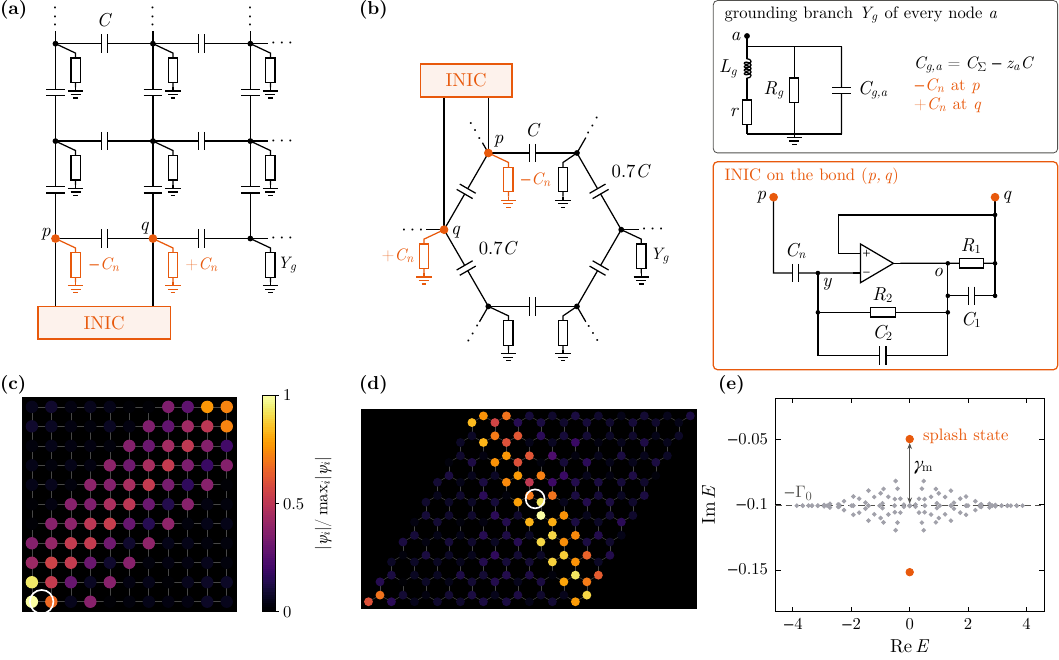}
    \caption{\textbf{One negative-impedance converter (INIC) yields the splash state in an otherwise reciprocal circuit.} (a,b) Circuits of a $3\times3$ corner region of the $11\times11$ square lattice (a) and of one hexagon of the $10\times10$ honeycomb lattice (b). Each node $a$ is grounded through the branch $Y_g$ (box, not a resistor, detailed top right), with $C_{g,a}$ lowered (raised) by $C_n$ at $p$ ($q$) (orange), and the INIC (bottom right) is connected in parallel with the bond $(p,q)$. (c,d) Splash state $\abs{\psi}/\max\abs{\psi}$ reconstructed from SPICE for the realization of median amplitude overlap $\mathcal{O}$ [Eq.~\eqref{eq:overlap}] among $20$ with $\pm1\%$ tolerances ($\mathcal{O}=0.992$ and $0.996$, white circle: INIC bond), revealing the same lines as in Figs.~\ref{fig_1}(b) and \ref{fig_3}(b) despite component tolerances. (e) Spectrum of $H$ [Eq.~\eqref{eq:Hcircuit}] (square lattice, nominal values, grey dots), in which the pair split off by the INIC (orange) lies at $\pm\gamma_{\rm m}$ about the uniform loss $-\Gamma_0$ (dashed), in excellent agreement with exact diagonalization. Parameters used are $C=10$~nF, $L_g=100~\mu$H, $Q=100$ and $C_n=4.7$~nF ($\delta=0.235$), with all others given in Sec.~\ref{sec:circuit}A.}
    \label{fig_S_circuit}
\end{figure*}

At nominal component values, the upper eigenvalue of the pair split off by the INIC has the largest $\Im E$ in both lattices [Fig.~\ref{fig_S_circuit}(e)], and its eigenstate has $\mathcal{O}>0.99999$. Its splitting, $\gamma_{\rm m}/\delta=0.2174$ and $0.1077$ for the square and honeycomb lattices, lies within $0.5\%$ of $\gamma_{\rm ED}/\delta=0.2168$ and $0.1072$. Crucially, this agreement is robust to the tolerances of all components, which we draw uniformly within $\pm2\%$ for capacitors and inductors, $\pm20\%$ for $Q$ and $\pm1\%$ for resistors. Over $20$ such SPICE Monte Carlo realizations per lattice, the mean $\mathcal{O}$ is $0.966$ for the square and $0.986$ for the honeycomb lattice, with a minimum of $0.935$. With $\pm1\%$ tolerances, the realizations of median $\mathcal{O}$ reach $\mathcal{O}=0.992$ and $0.996$, and retain the pronounced line shape of the splash state [Figs.~\ref{fig_S_circuit}(c) and \ref{fig_S_circuit}(d)].

We complement SPICE with a single-frequency model of the square circuit, in which the op amp has a single pole. For a gain--bandwidth product $f_t=20$~MHz, this model agrees with SPICE to about $1\%$ in $\gamma_{\rm m}$ at nominal values, but, unlike the Middlebrook check, does not test stability at each parameter point. It shows that $\abs{\gamma_{\rm m}-\gamma_{\rm ED}}<0.02\,\gamma_{\rm ED}$ for $f_t\ge15$~MHz, and that the centering removes a uniform loss exactly. By contrast, a loss on the bonds survives the centering, such that a large series resistance of the bond capacitors can hand the largest $\Im E$ to a state at the top of the band.

\section{Proposed realization with ultracold atoms}
\label{sec:atoms}

\begin{figure*}
    \centering
    \includegraphics[width=\linewidth]{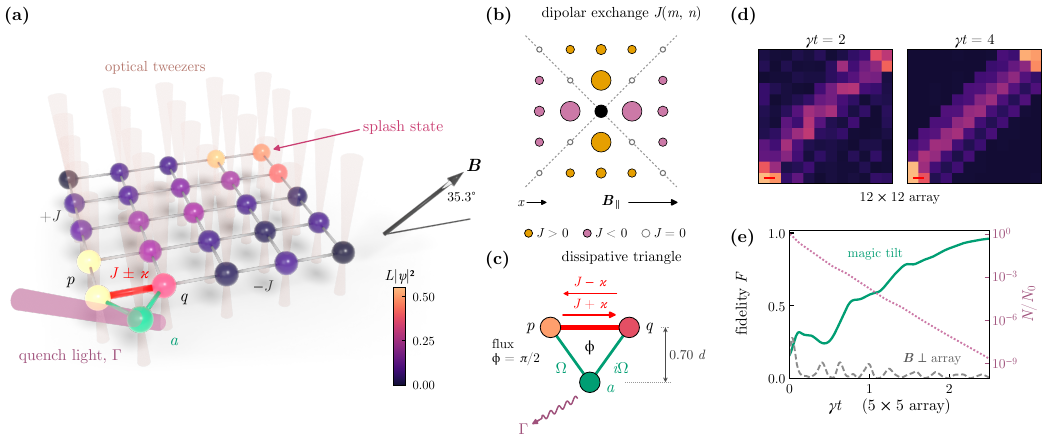}
    \caption{\textbf{A splash state from a single lossy auxiliary atom.} (a) Proposed Rydberg tweezer array of $5\times5$ atoms (colour: density $L\abs{\psi}^2$ of the resulting splash state). The bond $(p,q)$ (red) is rendered non-reciprocal, with hoppings $J\pm\kappa$, by an auxiliary atom $a$ (green) quenched at the rate $\Gamma$, while all other atoms are quenched at the weaker rate $2\kappa$ (not drawn). The quantization axis $\bv B$ is tilted by $35.3^\circ$ from the lattice axis $x$. (b) Exchange amplitude $J(m,n)$ [Eq.~\eqref{eq:Jmn}] between the central atom (black) and its neighbours (areas indicate magnitudes), revealing that it vanishes on the diagonals (dashed) and is odd under the mirror $x\leftrightarrow y$, which protects $L$ exact zero modes ($\bv B_\parallel$ is the in-plane component of $\bv B$). (c) The dissipative triangle of Eq.~\eqref{eq:Ha}, whose two couplings to $a$ differ in phase by $\phi=\pi/2$ when $a$ sits $0.70$ lattice spacings $d$ from the midpoint of the bond. (d) Simulated density $L\abs{\psi}^2$ of an excitation released at $p$ on a $12\times12$ array, indicating a splash state resolved as a line, although the surviving fraction is only $N/N_0\sim10^{-16}$ at $\gamma t=2$. (e) The same simulation on the $5\times5$ array of (a), where $\gamma=0.109J$, revealing that the fidelity $F$ with the splash state (solid, left axis) rises while the surviving fraction $N/N_0$ (dotted, right axis) decays, whereas no splash state forms for $\bv B$ perpendicular to the array (dashed). Simulations include the full $1/r^3$ tail of Eq.~\eqref{eq:Jmn}. Parameters used are $\kappa=0.5J$ and $\Gamma=18J$.}
    \label{fig_S_atoms}
\end{figure*}

This section substantiates the statement of the Conclusion that splash states can manifest in cold-atom quantum simulators. A splash state requires only two ingredients, namely a Hermitian lattice $H_0$ with a level on nested lines, and one non-reciprocal bond. In the frame of Eq.~\eqref{eq:V}, all other bonds are reciprocal, such that no non-Hermiticity has to be engineered away from the bond $(p,q)$. We show how both ingredients can be obtained with ultracold atoms, in optical lattices and in Rydberg tweezer arrays (Fig.~\ref{fig_S_atoms}). Since atoms offer loss but no gain, we also state explicitly what such a realization demands. Throughout this section, $\hbar=1$ and the hopping amplitude $J$ of $H_0$ is restored.

\subsection{A non-reciprocal bond from loss alone}

A non-reciprocal bond is obtained from loss alone if its two sites are coupled to one common auxiliary state $\ket{a}$ that decays at a rate $\Gamma$~\cite{metelmann2015nonreciprocal,gou2020tunable,liang2022dynamic,li2020topological} [Fig.~\ref{fig_S_atoms}(c)],
\begin{equation}
    H_a=\Omega\qty(\dyad{a}{p}+e^{i\phi}\dyad{a}{q}+\mathrm{H.c.})-\frac{i\Gamma}{2}\dyad{a}.
    \label{eq:Ha}
\end{equation}
For $\Gamma\gg\Omega,J$, the auxiliary state can be eliminated, which leaves the two sites with the non-Hermitian term
\begin{equation}
    -i\kappa\qty(\ket{p}+e^{-i\phi}\ket{q})\qty(\bra{p}+e^{i\phi}\bra{q})
    \;\overset{\phi=\pi/2}{=}\;\kappa\qty(\dyad{p}{q}-\dyad{q}{p})-i\kappa\qty(\dyad{p}+\dyad{q}),
    \qquad\kappa=\frac{2\Omega^2}{\Gamma}.
    \label{eq:Sigma}
\end{equation}
Its first part is the perturbation $V$ of Eq.~\eqref{eq:V} with $2\delta J=\kappa$. A flux $\phi=\pi/2$ through the triangle $(p,q,a)$ thus renders the bond non-reciprocal, with hoppings $J\pm\kappa$. Its second part is a loss on the two sites of the bond. If all other sites are given the same amplitude loss rate $\kappa$, the lattice is described by
\begin{equation}
    H_{\rm eff}=H_0+V-i\kappa,
    \label{eq:Heff}
\end{equation}
which is Eq.~\eqref{eq:V} up to a uniform decay.

A uniform decay does not affect the normalized state. For non-interacting atoms, the density of those atoms that remain in the lattice is $\abs{\psi(t)}^2$ with $\psi(t)=e^{-iH_{\rm eff}t}\psi(0)$~\cite{daley2014quantum}. No postselection is hence required beyond imaging the remaining atoms, as in the existing cold-atom realizations of non-Hermitian Hamiltonians~\cite{liang2022dynamic,ren2022chiral,zhao2025two}. The splash state is then the longest-lived state of the lattice, with decay rate $\kappa-\gamma$ instead of $\kappa$.

Such a construction is not fine tuned. A bond with hoppings $J+h\pm\kappa$ supports the splash state for all $\abs{h}<\kappa$ (End Matter), and a mismatch of $\pm20\%$ between the loss rates on and off the bond leaves the splash state unchanged (fidelity above $0.99$), with its separation in $\Im E$ from the next state changing by at most $20\%$. The flux matters more: Although $\gamma$ does not depend on $\phi$ to first order, it is only for $\phi=\pi/2$ that $V$ is antisymmetric and leaves all nondegenerate states of $H_0$ unaffected to first order. Accordingly, the separation in $\Im E$ between the splash state and the next state decreases from $0.070J$ at $\phi=\pi/2$ to $0.009J$ at $\phi=0$ ($L=5$, $\kappa=0.5J$, nearest-neighbor hopping).

Additionally, loss alone is unfavourable, since the number of atoms decays as $e^{-2\kappa t}$ until the splash state dominates, whereas the splash state emerges on the time scale $\gamma^{-1}$, with $\kappa/\gamma=2(L+1)/\sqrt6$ for the corner bond [End Matter Eq.~\eqref{eq:gammasq}]. The fraction of atoms that remains once the splash state has formed therefore decreases exponentially with $L$. Passive realizations are hence restricted to small lattices, as quantified below. This restriction is absent in platforms with gain, such as topolectrical circuits.

\subsection{Optical lattices}

Non-interacting bosons~\cite{roati2008anderson} in a square optical lattice bounded by a box potential~\cite{gaunt2013bose} realize $H_0$ on $L\times L$ sites, with $J/2\pi$ of order $0.1$ to $1$~kHz. The level $E=0$ requires equal hopping along the two lattice axes and a flat potential. For the auxiliary state, we propose a second hyperfine state, held by a state-selective tweezer next to the bond, to which the atoms on $p$ and $q$ are coupled by a two-photon Raman transition. The Raman beams imprint the phase $\phi=\Delta\bv k\cdot(\bv r_q-\bv r_p)$ of their wave-vector difference $\Delta\bv k$, as in laser-assisted tunneling~\cite{aidelsburger2013realization,miyake2013realizing}, and light resonant with the second hyperfine state alone removes it at the rate $\Gamma$. The remaining sites are depleted by weak resonant light that is shaped to leave $p$ and $q$ dark, with localized dissipation of this kind being well established~\cite{barontini2013controlling}. The atoms are released from a tweezer at site $p$ and imaged with single-site resolution~\cite{bakr2009quantum}. With $N_0=10^6$ atoms and $\kappa=0.5J$, about $700$ atoms remain at $\gamma t=1$ for $L=4$ and about $150$ for $L=5$, when the fidelity with the splash state has reached $0.69$ and $0.64$, respectively.

\subsection{Rydberg tweezer arrays}

Rydberg atoms, i.e., atoms excited to a state of large principal quantum number $n$, interact strongly over distances of several micrometers, and can be held one by one in arrays of optical tweezers~\cite{browaeys2020many}. Let all atoms of a square array be prepared in a Rydberg $S$ state, except for one atom in a neighboring $P$ state. Two atoms can swap these states through their dipole-dipole interaction, such that the $P$ excitation hops from atom to atom like a particle on a lattice~\cite{barredo2015coherent,deleseleuc2019observation,chen2023continuous}. This realizes $H_0$, with the atoms as its sites. The hopping amplitude is proportional to $(1-3\cos^2\theta)/r^3$, where $r$ is the distance between the two atoms and $\theta$ is the angle between the line joining them and the quantization axis, which is set by a magnetic field $\bv B$.

Unlike the hopping in an optical lattice, this exchange is long ranged, which is a priori detrimental. For $\bv B$ perpendicular to the array, $\theta=90^\circ$ for every pair of atoms and the exchange is isotropic. Its tail to the diagonal neighbors, $35\%$ of the nearest-neighbor amplitude, then removes the degeneracy altogether, and $H_0$ has no zero mode. Remarkably, the degenerate level is restored exactly by tilting $\bv B$ from the normal towards the lattice axis $x$ until it makes an angle of $35.3^\circ$ with $x$, where $\cos^2\theta=2/3$ along $x$ [Fig.~\ref{fig_S_atoms}(a)]. Two atoms separated by $(m,n)$ lattice spacings $d$ then exchange with
\begin{equation}
    J(m,n)=J\,\frac{n^2-m^2}{(m^2+n^2)^{5/2}},
    \label{eq:Jmn}
\end{equation}
which is shown in Fig.~\ref{fig_S_atoms}(b). It equals $\mp J$ on the bonds along $x$ and $y$, a sign difference that is removed by the transformation $\ket{x,y}\to(-1)^x\ket{x,y}$, and it vanishes identically on the diagonals, which lie at the angle where $1-3\cos^2\theta=0$. More importantly, $J(m,n)=-J(n,m)$, i.e., exchanging the two lattice axes reverses the sign of every hopping, however distant. The mirror $x\leftrightarrow y$ therefore maps $H_0$ onto $-H_0$ for the entire $1/r^3$ tail, and pairs every state of energy $E$ with a state of energy $-E$. Since this mirror leaves the $L$ sites of the main diagonal invariant, there are $L$ more mirror-even than mirror-odd states. At least $L$ states thus remain unpaired, and these are exact zero modes. They form the level $E=0$ on nested lines: In the Brillouin zone, the dispersion of $H_0$ is odd under $k_x\leftrightarrow k_y$ and vanishes on the lines $k_x=\pm k_y$. Numerically, we find exactly $L$ zero modes for all $L\le12$, and a reversed corner bond yields a splash state with $\gamma=0.363\,\delta J$ for $L=6$, against $0.350\,\delta J$ for nearest-neighbor hopping alone.

The same field provides the flux $\phi$. A $P$ state has several orientations, labeled by the magnetic quantum number $m_J$, which $\bv B$ separates in energy. Let the excitation of the lattice be $\ket{nP_{3/2},m_J=3/2}$, and let the auxiliary atom accept it in a different orientation, $\ket{nP_{3/2},m_J=-1/2}$, which a local light shift~\cite{deleseleuc2017optical} tunes into resonance. Since this exchange changes the total magnetic quantum number by two, the excitation acquires a phase that depends on the direction of the hop. Its amplitude, proportional to $\sin^2\theta\,e^{2i\varphi}/r^3$, carries twice the azimuthal angle $\varphi$ of the line joining the two atoms about $\bv B$~\cite{peter2015topological,lienhard2020realization}, and the resulting chiral motion of an excitation around three atoms has been observed~\cite{lienhard2020realization}. The flux is hence set by geometry alone, namely by the position of the auxiliary atom. For an auxiliary atom placed outside the array, $0.70\,d$ from the midpoint of the bond, the two couplings have equal magnitude $\Omega=2.1J$ and a phase difference $\phi=\pi/2$ [Fig.~\ref{fig_S_atoms}(c)]. The decay $\Gamma$ is provided by a laser that couples the $P$ state of the auxiliary atom to a short-lived state, known as quenching, and the loss on the other atoms by the same means with weaker light. For $J/2\pi\sim1$~MHz at $d\sim10~\mu$m and $\kappa=0.5J$, the splash state of a $5\times5$ array forms within $\gamma^{-1}=9.2/J\approx1.5~\mu$s, well within the lifetime of the Rydberg states. As the array holds a single excitation, $N/N_0$ is here the probability that the excitation is still present at the end of a run, and only these runs are kept. This restricts first experiments to $3\times3$ arrays, where it is $4\times10^{-3}$ at $\gamma t=1$.

\subsection{Expected observables and requirements}

Figure~\ref{fig_S_atoms}(e) shows a simulation of the Rydberg array for $L=5$, including the auxiliary atom with $\Gamma=18J$, its exchange with all atoms of the array, and the full tail of Eq.~\eqref{eq:Jmn}. The state with the largest $\Im E$ is the splash state, with $86\%$ of its weight within one site of the diagonal. Its growth rate relative to the uniform decay is $\gamma=0.109J$, and it is separated from the next state by $0.094J$. An excitation released at $p$ reaches a fidelity of $0.58$, $0.79$ and $0.89$ with the splash state at $\gamma t=1$, $1.5$ and $2$, with surviving fractions of $2\times10^{-4}$, $4\times10^{-6}$ and $9\times10^{-8}$. For $\bv B$ perpendicular to the array, by contrast, the fidelity decays to zero and the separation drops to $0.014J$, which provides a direct control experiment for the role of the degenerate level. On such a small array, the splash state is a band three sites wide. Its shape as a line is resolved on larger arrays, as shown for $L=12$ in Fig.~\ref{fig_S_atoms}(d), where the fidelity reaches $0.80$ at $\gamma t=2$ and $0.99$ at $\gamma t=4$. There, however, the surviving fraction has dropped to $10^{-16}$ already at $\gamma t=2$, which illustrates the price of loss discussed above.

The requirements follow from the necessary conditions of the End Matter: Hermitian imperfections must split the level by less than $\gamma$. Since $\gamma$ is proportional to $\kappa$, which can be chosen comparable to $J$, this is not restrictive. Random displacements of the atoms by $1\%$ of $d$ reduce $\gamma$ by $7\%$ and leave the splash state unchanged. A deviation of $0.5^\circ$ in the tilt of $\bv B$ likewise reduces $\gamma$ by $7\%$, and the weight of the splash state within one site of the diagonal from $86\%$ to $76\%$. The limiting factor is therefore the exponential decay of the surviving fraction, $N/N_0\sim e^{-2(\kappa-\gamma)t}$, rather than the precision of the lattice.

\end{document}